\documentclass{article}
\usepackage[OT2,OT1]{fontenc}
\newcommand\cyr
{
\renewcommand\rmdefault{wncyr}
\renewcommand\sfdefault{wncyss}
\renewcommand\encodingdefault{OT2}
\normalfont
\selectfont
}
\DeclareTextFontCommand{\textcyr}{\cyr}

\newenvironment{bprooftree}
  {\leavevmode\hbox\bgroup}
  {\DisplayProof\egroup}

\usepackage{latexsym}
\usepackage{amsmath,amssymb,amscd}
\usepackage{bussproofs}
\usepackage{graphicx}
\graphicspath{ {images/} }
\usepackage{xspace}
\usepackage{amsmath,amssymb,amscd,amsfonts,latexsym}
\usepackage{bussproofs}
\usepackage{color}
\usepackage{multicol}
\usepackage[english]{babel}
\usepackage{tikz}
\usetikzlibrary{matrix}
\usetikzlibrary{positioning}
\usepackage{yfonts}
\usepackage{natded}
\usepackage{proof}
\usepackage{setspace}

\newtheorem{theorem}{Theorem}

\newtheorem{proposition}[theorem]{Proposition}

\usepackage{url}
\usepackage[linktoc=all,hidelinks,colorlinks=true,linkcolor=blue,citecolor=blue]{hyperref}

\usepackage{esvect}

\title{Logical Ecumenism Through Inferential Reinterpretation: a Play in Three Acts}

\author{Victor Barroso-Nascimento}
\date{}
\begin{document}
\maketitle

\begin{abstract} 
It has recently been argued that ecumenical systems may be obtained either by interpreting the connectives of a logic into another or by interpreting its very notion of proof \cite{GlivenkoEcumenical}. This paper advances a novel perspective in which ecumenism is achieved through reinterpretation of contested inferences, arguing that it allows the difference to be characterised in an interesting way. It also shows that this idea can be implemented both in natural deduction and in sequent calculus, producing very different results in each setting.  Following a long tradition of dialogical presentations in logic and philosophy, the paper is written in the form of a play. The ideas are presented through a humorous dialogue between two fictional characters, the French philosopher Louis Charles Perrault and the British mathematician Eleanor Pembridge. 
\end{abstract}

\setcounter{secnumdepth}{3}

\section{Introduction}

Logical ecumenism is an approach to logic that aims to allow different (often rival) logics to peacefully coexist in the same formal environment \cite{DBLP:journals/Prawitz15}\cite{EcumenismoMestrado}. Building on the ackowledgement made by logical pluralism \cite{Beall2000-BEALP}\cite{sep-logical-pluralism}\cite{SofiaAbelha} that there exists multiple meaningful logics, it focuses on the design of frameworks capable of reflecting the meaning that different logics assign to logical connectives. This can be accomplished both from a syntactic perspective, in which inferences characteristic of a given logic are represented in another \cite{DBLP:journals/Prawitz15}, and from a semantic one, in which propositions of different logics are assigned contents corresponding to their intended meanings \cite{ecumenicalviewprooftheoreticsemantics}. That this is not a trivial task is shown by a result which proves that some natural combinations are prone to collapse \cite{Binder2022}. A useful result in this regard is presented in \cite{Rasga2025-RASFTT}, which uses translations to provide conditions under which logics can be combined without producing collapses.

It has recently been suggested that different ecumenical frameworks may be obtained depending on whether one focuses on reinterpreting the meaning logics assign to connectives or the meaning they assign to proofs \cite{GlivenkoEcumenical}. Although the authors provide concrete examples of systems that seem to illustrate this, they do not present general criteria for distinguishing the two approaches or ascertaining which perspective a given ecumenical system adopts.  This paper advances a new approach to logical ecumenism in which ecumenical systems are obtained by reinterpreting the inferences of a given logic, which is then used to provide a precise characterisation of this difference. The approach also offers general, proof-theoretic criteria for justifying reinterpretations and determining which ones are ecumenically acceptable and which ones are not.

%Although the consequences ecumenism has for structural proof theory have been explored before \cite{Krauss-P1}\cite{Pereira2024-PERTAP-7}, most ecumenical systems are obtained by providing rules or semantic characterizations for ecumenical \textit{connectives}, as opposed to ecumenical \textit{inferences}. This paper aims to fill this gap by motivating and further developing approaches to ecumenism focused on reintepretations of proofs and inferences.

Our discussions are presented in the form of a humorous dialogue between Louis Charles Perrault, a French philosopher, and Eleanor Pembridge, a British mathematician. This follows a long dialogical tradition in philosophy that goes back to the Socratic dialogues \cite{Cooper1997-COOPCW-3}, which is strongly associated to logic in particular \cite{DutilhNovaes_2020}. It is worthy of notice that Arend Heyting's own introductory book on intuitionism follows the same format \cite{Hey56}. Suffice to say, this is a purely fictional story; any resemblance to practicing logicians is purely coincidental. Even if that was not the case, any opinions written here are the author's own.

\section{The Importance of Being Ecumenical}

\textit{Louis Charles Perrault arrives at a café in rainy London. He takes out his pocket watch and duly checks the time. Enters the ever punctual Eleanor Pembridge. }

\medskip

\noindent LCP: Ah, Ella! Long time no see!

\smallskip

\noindent EP: Good afternoon, dear Louis! It's really good to see you! How are you finding London so far?

\smallskip

 \noindent LCP: Not nearly as cold as one could wish for, but I guess it'll have to do!

 \smallskip

 \noindent EP: Let's talk business, shall we? I just finished reading the manuscript you sent me, and found it really interesting. I am convinced now that we have to be careful about how ecumenical systems are defined, as in the case of universal quantification we have equally good definitions that are nevertheless very different \cite{GlivenkoEcumenical}. I also found the final section very interesting. The argument that ecumenical systems may be obtained either by changing our understanding of proofs or how we read logical connectives striked me as particularly persuasive.

 \smallskip

 \noindent LCP: Indeed! This point is quite important; it is essential for ecumenism that we discuss what conceptual compromises the rival logicians must partake in. This is one of the reasons why ecumenical discussions are not merely comments on translations between logics! It is absolutely essential that we have a sound understanding of the underpinnings of ecumenical systems. For instance, I remember that a recent paper provided a proof-theoretic ecumenical semantics in which an intuitionistic formula is supported whenever there is a construction of it, but a classical formula requires only that the formula be consistent \cite{ecumenicalviewprooftheoreticsemantics}. This is a direct formalisation both of the usual interpretation of intuitionistic logic in terms of constructions \cite{Brouwer1981-BROBCL}\ and of Hilbert's idea that mathematical truth is a consequence of syntactic consistency \cite{ConsistencyHillbert61554c58-c869-34f0-b322-2cff263d9ae0}! I don't see how one could reach such a characterization by focusing only on how one logic is embedded into another.

%\cite{Hilbert1900}\cite{Hilbert1979-HILMPL}

%cite{Hey56}\cite{dummett1991logical}
 
\smallskip

\noindent EP: Couldn't agree more. In fact, I recently stumbled upon a second example that reinforces this point. It's quite clear to me that the translations due to Gentzen, Gödel and Kuroda are directly related to  intuitive meanings we could assign to logical constants, but people often forgot about the translation due to Krivine \cite{Ferreira2012-FEROTR-12}. Krivine translates atoms $p$ into their negations $\neg p$, and then proceeds to essentially transform every formula into a formula classically equivalent to its negation. Since Glivenko's theorems tells us that classical and intuitionistic logic coincide in the negative fragment, and therefore also with respect to all doubly negated formulas, they also guarantee that this translation works. If we took a photo of classical logic, Krivine's translation would be its negative. This is obviously a mere syntactic tool! It makes no sense to say that the meaning of every sentence has to be defined in terms of the meaning of its negation.

\smallskip

\noindent LCP: I didn't realise this! That's a really good example! The accusations that ecumenism is just Gentzen, Gödel and Kuroda's translations in disguise will certainly be appear again in the future, so I'll keep this in mind!

\smallskip

\noindent EP: Going back to the original point, I agree that there are at least two ways of motivating ecumenical systems, but I don't really see how to deal with the ones based on proofs. I remember a student of yours once created a system along those lines \cite{EcumenismoMestrado}, but I'm not convinced that there is a general principle behind it.

\smallskip

\noindent LCP: This is precisely what I wanted to talk to you about. Please, allow me.

\smallskip

\noindent

\noindent \textit{Louis Charles picks a napkin and produces an intricately ornamented pen from his pocket, the kinds of which only a true gentleman could possess.}

\smallskip

\noindent LCP: You see, definitions for -- say, natural deduction -- often use rule schemas to deal with inferences. They are meant to stand for every possible substitution instance instead of being standalone objects. We may refer only to schemas if we want to prove results such as normalisation \cite{Prawitz1965-PRANDA}, but in some contexts it's more interesting to deal directly with instances of them. Definitions used in proof-theoretic semantics are a good example. Since derivability in atomic systems is not necessarily closed under atomic substitution, atomic rules are defined as inferences between particular atomic sentences instead of schemas \cite{10.1093/jigpal/jzv021}\cite{Schroeder-Heister2016-SCHASI-16}. Sometimes we even have to define structural manipulations for those inferences, which is often the case in proof-theoretic semantics reliant on normalisation processes \cite{DAragonaForthcoming-DARSRI}\cite{PiccolominiDAragona2023-PICPEG}. I think this perspective might be useful for proof-based ecumenism, and I believe it even allows us to analyse the connectives-based approach from a different point of view! For instance, consider the traditional \textit{reductio ad absurdum} rule, and let me write down one possible way of defining ecumenical assertion conditions for classical formulas \cite{GlivenkoEcumenical}\cite{EcumenismoMestrado}:

\begin{prooftree}
    \AxiomC{$[\neg A]$}
    \noLine
    \UnaryInfC{.}
     \noLine
    \UnaryInfC{.}
     \noLine
    \UnaryInfC{.}
     \noLine
    \UnaryInfC{$\bot$}
    \RightLabel{\tiny{$RAA$}}
    \UnaryInfC{$A$}
    \DisplayProof
        \qquad \qquad \qquad
      \AxiomC{$[\neg A]$}
    \noLine
    \UnaryInfC{.}
     \noLine
    \UnaryInfC{.}
     \noLine
    \UnaryInfC{.}
     \noLine
    \UnaryInfC{$\bot$}
    \RightLabel{\tiny{$I^c$}}
    \UnaryInfC{$A^c$}
\end{prooftree}

\noindent LCP: There are at least two ways of visualising how one rule schema relates to the other. The first one is to say that the schema $I_c$ is an ecumenical translation of the schema $RAA$, meaning that it says what the intuitionistic logician should interpret as the schematic assertion conditions for $A^c$. The second is to say that it is a translation of all instances of $RAA$, not of the schema. In this case the translation just so happens to map every instance of $RAA$ with $A$ substituted by a particular formula $B$ to an inference $I_c$ with $A$ substituted by the same $B$, so the translation ends up producing the same schema for the premise of $I_c$. But this only happens because the translation treats all instances of $RAA$ in the same way! We could instead have defined a translation $T$ that treats instances $\alpha$ of $RAA$ with $A = B \lor C$ and instances $\beta$ with $A = B \to C$ differently:

\begin{prooftree}
    \AxiomC{$[\neg A \lor B ]$}
    \noLine
    \UnaryInfC{$.$}
     \noLine
    \UnaryInfC{$.$}
     \noLine
    \UnaryInfC{$.$}
     \noLine
    \UnaryInfC{$\bot$}
    \RightLabel{\tiny{$RAA, \alpha$}}
    \UnaryInfC{$A \lor B$}
    \DisplayProof
    is translated as
    \AxiomC{$[\neg A]$}
    \noLine
    \AxiomC{$[\neg B]$}
    \BinaryInfC{$.$}
     \noLine
    \UnaryInfC{$.$}
     \noLine
    \UnaryInfC{$.$}
     \noLine
    \UnaryInfC{$\bot$}
    \RightLabel{\tiny{$RAA, T[\alpha]$}}
    \UnaryInfC{$A \lor_c B$}
\end{prooftree}

\bigskip

\begin{prooftree}
    \AxiomC{$[\neg A \to B ]$}
    \noLine
    \UnaryInfC{$.$}
     \noLine
    \UnaryInfC{$.$}
     \noLine
    \UnaryInfC{$.$}
     \noLine
    \UnaryInfC{$\bot$}
    \RightLabel{\tiny{$RAA, \beta$}}
    \UnaryInfC{$A \lor B$}
    \DisplayProof
    is translated as
    \AxiomC{$[A]$}
    \noLine
    \AxiomC{$[\neg B]$}
    \BinaryInfC{$.$}
     \noLine
    \UnaryInfC{$.$}
     \noLine
    \UnaryInfC{$.$}
     \noLine
    \UnaryInfC{$\bot$}
    \RightLabel{\tiny{$RAA, T[\beta]$}}
    \UnaryInfC{$A \to_c B$}
\end{prooftree}

\noindent LCP: We can either provide translations for all instances of $RAA$ or single out important ones and leave out the others. For instance, if we agree with Prawitz's claim that conjunction is a shared connective \cite{DBLP:journals/Prawitz15}, there would be no reason for translating instances of $RAA$ with $A = A \land B$. It's easy to see that this is entirely reasonable in particular contexts, such as when one is interested in theorems instead of deductions. As I mentioned to you in our last meeting, not very long ago I encountered a brief reference in an unpublished handwritten note I found between the pages of an old book in the secret underground library of Krakow to a seldomly mentioned result of Gödel \cite{Godel1986} showing that, if one only considers proofs of theorems, intuitionistic and classical logic are indistinguishable in the fragment contaning only conjunction and negation. For those who do not agree with Prawitz, we could instead adopt the perspective developed by Peter Krauss in an unpublished note \cite{Krauss-P1} and also define translations for conjunction.

\smallskip

\noindent EP: Your uncanny ability to remember arcane results and esoteric references never ceases to amaze me.

\smallskip

\noindent \textit{Louis Charles continues, characteristically unfazed.}

\smallskip

\noindent LCP: If those translations are now interpreted as definitions of assertion conditions for ecumenical operators,  we may agree with Gentzen's insight that eliminations rules are, in a sense, mere consequences of those definitions \cite{gentzen1969}\cite{Gentzen1964-GENIIL-2}, which is more generally expressed in Prawitz's inversion principle \cite{Prawitz1965-PRANDA}, to obtain their corresponding elimination rules. If we rename the instances as applications of rules $I \lor_c$ and $I \to_c$, it can be done like this:

\begin{prooftree}
     \AxiomC{$[\neg A]$}
    \noLine
    \AxiomC{$[\neg B]$}
    \BinaryInfC{$.$}
     \noLine
    \UnaryInfC{$.$}
     \noLine
    \UnaryInfC{$.$}
     \noLine
    \UnaryInfC{$\bot$}
    \RightLabel{\tiny{$I \lor_c$}}
    \UnaryInfC{$A \lor_c B$}
    \DisplayProof
    is inverted to yield
    \AxiomC{$A \lor_c B$}
    \AxiomC{$\neg A$}
    \AxiomC{$\neg B$}
      \RightLabel{\tiny{$E \lor_c$}}
    \TrinaryInfC{$\bot$}
\end{prooftree}

\begin{prooftree}
     \AxiomC{$[A]$}
    \noLine
    \AxiomC{$[\neg B]$}
    \BinaryInfC{$.$}
     \noLine
    \UnaryInfC{$.$}
     \noLine
    \UnaryInfC{$.$}
     \noLine
    \UnaryInfC{$\bot$}
    \RightLabel{\tiny{$I \to_c$}}
    \UnaryInfC{$A \to_c B$}
    \DisplayProof
    is inverted to yield
    \AxiomC{$A \to_c B$}
    \AxiomC{$A$}
    \AxiomC{$\neg B$}
      \RightLabel{\tiny{$E \to_c$}}
    \TrinaryInfC{$\bot$}
\end{prooftree}

\noindent LCP: I'm not entirely sure I agree with the commonly held opinion that Gentzen's insight is general and applies to all, or most, conceptually justifiable logics. I wouldn't even agree that, in the context of proof-theoretic semantics, this is necessary to make rules meaning-conferring. Gentzen himself appears to have been very careful in how he phrased his remark\footnote{Despite its current attribution to the fictional Louis Charles Perrault, this is an observation made by Prof. Luiz Carlos Pereira after the author voiced his own opinion against claims that the insight should be considered a general, meaning-conferring property of proof systems, as opposed to an interesting feature which is nevertheless restricted to particular logics.}. My position is instead much closer to a combined view \cite{FrancezProof10.1093/logcom/exu035} in which elimination, introduction, and even other proof rules may come together to determine the meaning of logical operators and of deductions in general. I do believe, however, that the insight can be used in this particular context, so I'll leave that debate for another occasion.

\smallskip

\noindent EP, sarcastically: Ever the contrarian!

\smallskip

\noindent

\noindent LCP: That those translations are reasonable, in the sense that they recover the inferences that classical logicians do not want to lose, becomes a matter of proof. I believe the most important criterion has to be one of deductive equivalence between the schema instance and its translation, as else the classical logician could argue that something was lost. In other words, we need to show that, if we add the rules obtained after the translation to the original logic and consider them grounds for obtaining the original conclusion, the grounds for applying the original rule has to provide sufficient grounds for applying its translation, and vice-versa. Perhaps an example will clarify what I mean by this. In the case we are dealing with, we just add the rules $I \to_c$ and $\lor_c$ to classical logic and redefine their conclusions as being the original $A \lor B$ and $A \to B$, respectively:

\medskip

\begin{prooftree}
    \AxiomC{$[\neg A]$}
    \noLine
    \AxiomC{$[\neg B]$}
    \BinaryInfC{$.$}
     \noLine
    \UnaryInfC{$.$}
     \noLine
    \UnaryInfC{$.$}
     \noLine
    \UnaryInfC{$\bot$}
    \RightLabel{\tiny{$I \lor^{*}_{c}$}}
    \UnaryInfC{$A \lor B$}
    \DisplayProof
    \qquad \qquad \qquad
    \AxiomC{$[A]$}
    \noLine
    \AxiomC{$[\neg B]$}
    \BinaryInfC{$.$}
     \noLine
    \UnaryInfC{$.$}
     \noLine
    \UnaryInfC{$.$}
     \noLine
    \UnaryInfC{$\bot$}
    \RightLabel{\tiny{$I \to^{*}_c$}}
    \UnaryInfC{$A \to B$}
\end{prooftree}

\medskip

\noindent LCP: Then we show that, if there is a deduction $\Pi$ allowing us to apply $RAA$ to a disjunction, then $I \lor^{*}_{c}$ can be applied, and vice-versa. We can do it this way:

\medskip

\begin{prooftree}
    \AxiomC{$[A \lor B]^{5}$}
    \AxiomC{$[A]^1$}
    \AxiomC{$[\neg A]^2$}
     \RightLabel{\tiny{$E \to$}}
    \BinaryInfC{$\bot$}
    \AxiomC{$[B]^3$}
    \AxiomC{$[\neg B]^4$}
     \RightLabel{\tiny{$E \to$}}
    \BinaryInfC{$\bot$}
    \RightLabel{\tiny{$E \lor, 1, 3$}}
    \TrinaryInfC{$\bot$}
    \RightLabel{\tiny{$I \to, 5$}}
    \UnaryInfC{$\neg (A \lor B)$}
    \noLine
    \UnaryInfC{$\Pi$}
    \noLine
    \UnaryInfC{$\bot$}
    \RightLabel{\tiny{$I \lor^{*}_c, 2,4$}}
    \UnaryInfC{$A \lor B$}
\end{prooftree}

\medskip

\begin{prooftree}
    \AxiomC{$[\neg A]^1$}
    \AxiomC{$[\neg B]^2$}
    \noLine
    \BinaryInfC{$\Pi$}
    \noLine
    \UnaryInfC{$\bot$}
    \RightLabel{\tiny{$RAA, 1$}}
    \UnaryInfC{$A$}
  \RightLabel{\tiny{$I \lor$}}
  \UnaryInfC{$A \lor B$}
  \AxiomC{$[\neg (A \lor B)]^3$}
  \RightLabel{\tiny{$E \to$}}
  \BinaryInfC{$\bot$}
    \RightLabel{\tiny{$RAA, 2$}}
  \UnaryInfC{$B$}
   \RightLabel{\tiny{$I \lor$}}
  \UnaryInfC{$A \lor B$}
  \AxiomC{$[\neg (A \lor B)]^3$}
   \RightLabel{\tiny{$E \to$}}
  \BinaryInfC{$\bot$}
  \RightLabel{\tiny{$RAA, 3$}}
  \UnaryInfC{$A \lor B$}
\end{prooftree}

\medskip

\noindent LCP: In the case of implication, we can do it like this:

\medskip

\begin{prooftree}
    \AxiomC{$[A]^1$}
    \AxiomC{$[A \to B]^2$}
      \RightLabel{\tiny{$E \to$}}
    \BinaryInfC{$B$}
    \AxiomC{$[\neg B]^ 3$}
      \RightLabel{\tiny{$E \to$}}
    \BinaryInfC{$\bot$}
      \RightLabel{\tiny{$I \to, 2$}}
    \UnaryInfC{$\neg (A \to B)$}
      \noLine
    \UnaryInfC{$\Pi$}
    \noLine
    \UnaryInfC{$\bot$}
      \RightLabel{\tiny{$I \to^{*}_c, 1, 3$}}
    \UnaryInfC{$A \to B$}
\end{prooftree}

\medskip

\begin{prooftree}
    \AxiomC{$[A]^1$}
    \AxiomC{$[\neg B]^2$}
    \noLine
    \BinaryInfC{$\Pi$}
    \noLine
    \UnaryInfC{$\bot$}
    \RightLabel{\tiny{$RAA, 2$}}
    \UnaryInfC{$B$}
    \RightLabel{\tiny{$I \to, 1$}}
    \UnaryInfC{$A \to B$}
\end{prooftree}

\medskip

\noindent LCP: But notice that, in this case, we are reinterpreting the proof technique of $RAA$ by considering each connective independently. I believe the correct way of interpreting this is to say that, whenever our translation function is uniform and may be represented by a schematic translation, we are reintepreting the proof technique itself, therefore it is an ecumenical system in which we reinterpret a logic's notion of \textit{proof}.  On the other hand, if we treat each connective independently, even though our starting point is the same proof technique, we are providing each ecumenical connective with \textit{individualized assertoric grounds}. The assertion conditions are still defined by taking into account a proof technique, but now we are more interested in the impact that the technique has on each individual connective than in the technique itself. In both cases we are reinterpreting inferences, but in the first case we are reinterpreting \textit{proofs} and in the second we are providing a proof-theoretic reinterpretation of \textit{connectives}. Of course, there are different ways to do this. We could, for instance, reinterpret \textit{reductio ad absurdum} in terms of an ecumenical \textit{tertium non datur} rule:

\medskip

\begin{prooftree}
    \AxiomC{$[\neg A]$}
    \noLine
    \UnaryInfC{.}
    \noLine
    \UnaryInfC{.}
    \noLine
    \UnaryInfC{.}
    \noLine
    \UnaryInfC{$\bot$}
    \RightLabel{\tiny{$RAA$}}
    \UnaryInfC{$A$}
    \DisplayProof
    is translated as
    \AxiomC{$[A]$}
    \noLine
    \UnaryInfC{.}
    \noLine
    \UnaryInfC{.}
    \noLine
    \UnaryInfC{.}
    \noLine
    \UnaryInfC{$B$}
      \AxiomC{$[\neg A]$}
    \noLine
    \UnaryInfC{.}
    \noLine
    \UnaryInfC{.}
    \noLine
    \UnaryInfC{.}
    \noLine
    \UnaryInfC{$B$}
    \RightLabel{\tiny{$ETND$}}
    \BinaryInfC{$B^c$}
\end{prooftree}

\medskip

\noindent LCP: If we include one instance of $ETND$ for every $A$ and $B$, this is a reinterpretation of the proof technique, not of $A$ or $B$. On the other hand, we can provide different translations for particular instances of $RAA$ \cite[pg. 46]{EcumenismoMestrado}:

\medskip

\begin{prooftree}
    \AxiomC{$[\neg ( A \to B)]$}
    \noLine
    \UnaryInfC{.}
    \noLine
    \UnaryInfC{.}
    \noLine
    \UnaryInfC{.}
    \noLine
    \UnaryInfC{$\bot$}
    \RightLabel{\tiny{$RAA$}}
    \UnaryInfC{$A \to B$}
    \DisplayProof
    is translated as
\AxiomC{$[\neg B]$}
\noLine
\UnaryInfC{.}
\noLine
\UnaryInfC{.}
\noLine
\UnaryInfC{.}
\noLine
\UnaryInfC{$\neg A$}
\RightLabel{\tiny{$I \to^{**}_c$}}
\UnaryInfC{$A \to_c B$}
\end{prooftree}

\medskip

\noindent LCP: In this case, of course, we have the reinterpretation of a connective.

\smallskip

\noindent EP: I see. This is quite interesting! I though that, if we were to reinterpret inferences instead of formulas, we could only obtain proof-based ecumenism. Now I'm convinced this is not the case! So what matters is whether we are providing proof-theoretic grounds for a technique or for chosen connectives.

\smallskip

\noindent LCP: Precisely! So you see, dear Ella, I do believe this is a reasonable, fresh perspective on logical ecumenism that accounts for this specific difference!

\section{Mother Courage and her Sequents}

\noindent LCP: I did not, of course, call you here only to witness a monologue. I was mesmerised by your latest work on sequent calculus. You really do live up to your reputation as a living, breathing, sequent encyclopaedia!  I must confess that, although I gave it a lot of thought, I cannot see what those insights would look like in a sequent setting. \textit{Je suis désolée}! As a philosopher, I truly cannot make sense of this idea of reasoning with multiple conclusions. No wonder it's only popular amongst mathematicians and computer scientists. But you do know that I hold the unusual proclivities of your brethren in the highest regard!

%I have always found those definitions quite strange. 

\smallskip

\noindent EP, pretending not to have heard the second half: You're too kind, Louis. However, that paper was not really my work. It was my students'. I merely provided insight over the course of fifteen meetings, wrote a few proofs and repackaged the final version for it to be accepted in a big conference. I barely did anything and, frankly, I felt a little bit uncomfortable when they wrote my name on it. Alas, I'm pretty sure they would mutiny if I didn't accept it.

\smallskip

\noindent LCP: Woe is you!

\smallskip

\noindent EP: In any case, I do think I know how to view this from a sequent perspective. The secret is, I believe, to also take structural features of the system into account when defining translations. Here, let me show you.

\smallskip

\noindent \textit{Eleanor takes a small adorned notebook and a plain pen out of her purse, as the French habit of writing on napkins is unbecoming of the British.}

\smallskip

\noindent EP: I think the secret is to also take into account structural features of the calculi in the translations you are suggesting. In the case of sequents we are not only reinterpreting the notion of proof or the logical connectives, but also the meaning of the \textit{structure}. That structural features may also carry substantial logical content is made evident by, for instance, Display Calculi, in which every logical connective may have a corresponding structural marker \cite{Lyon2017-LYOTBO-2}. It is well known that, in most calculi, commas in the antecedent internalize conjunction, whereas commas in the succedent internalize disjunction. This is particularly evident in calculi with additive rules for those operators \cite{miller91apal}; from now on, I will only use those. To this I add that, when combined with this discrepancy in structural interpretation, the very act of separating sequents into succedent and antecedent allows a structural internalisation of \textit{negation}. This is so because of a certain symmetry between the two areas that corresponds to the De Morgan dualities  \cite{Downen}. For instance, consider the following proofs:

\medskip

\begin{prooftree}
    \AxiomC{}
    \RightLabel{\tiny{Axiom}}
    \UnaryInfC{$A \Rightarrow A$}
    \RightLabel{\tiny{$L \neg$}}
    \UnaryInfC{$A, \neg A \Rightarrow$}
     \RightLabel{\tiny{$L \land$}}
    \UnaryInfC{$A \land \neg A \Rightarrow$}
    \DisplayProof
    \qquad \qquad
      \AxiomC{}
    \RightLabel{\tiny{Axiom}}
    \UnaryInfC{$A \Rightarrow A$}
    \RightLabel{\tiny{$R \neg$}}
    \UnaryInfC{$\Rightarrow A, \neg A$}
     \RightLabel{\tiny{$R \lor$}}
    \UnaryInfC{$\Rightarrow A \lor \neg A$}
\end{prooftree}

\medskip

\noindent EP: In the left we have a proof of the law of non-contradiction, and in the right one of the excluded middle. Those proofs clearly employ similar reasoning; the only real difference is the side in which it unfolds. In a sense, both proofs are purely structural. In the first step of both proofs the only thing we do is send a formula from one side to the other, and in the second we just substitute the comma by a connective. The first step directly capitalizes on the fact that, since $\top$ is the unit of conjunction and $\bot$ of negation, the interpretation of the commas allow us to assume that every sequent implicitly contains $\top$ on the left and $\bot$ on the right, as both $A \land \top$ and $A \lor \bot$ are equivalent to $A$. This is implicitly used in most traditional calculi, as witnessed by the fact that derivations are interpreted as tautologies if they have an empty antecedent and as contradictions if they have an empty succedent. This structural definition of $\bot$ is what allows us to give equally structural definitions of negation and of the special rule called \textit{ex falso sequitur quodlibet}. In fact, I would even go as far as saying that negation is the only connective internalised by the structure on \textit{both sides}, as $L \neg$ and $R \neg$ are both characterised in terms of sending formulas from one side to the other. Conjunction is internalised by the commas on the left and disjunction by those on the right, but I would prefer to characterise their other rules as non-structural. Implication, just like negation, also has its right introduction rule internalised by the separation between antecedent and succedent, but I do not belive the same holds for its left rule.

%with empty antecedents are interpreted as tautologies and h empty succedents as contradictions

\smallskip

\noindent \textit{Louis Charles, who was already intensely focused, violently furrows his brows. To the inattentive viewer it would seem that he hasn't blinked in a while.  }

\smallskip

 \noindent EP: In natural deduction it is quite sensible to define $\neg A$ as $A \to \bot$ and explicitly include a rule for the \textit{ex falso}, but such structural features makes this counterproductive in sequent calculus. It's much simpler to just use an implicit $\bot$ an interpret the \textit{ex falso} as weakening with an empty succedent. The rule $L \neg$ becomes simpler than an application of $L \to$ introducing $A \to \bot$ on the right in calculi with explicit \textit{ex falso} rules, as one of the premises becomes redundant:

%Although the arrow separating both sides also internalises implication, I believe negation has more of a structural flavour, as $R \neg$ does not require any formula to be on the right side and $L \neg$ is symmetric to it. This also has to do, of course, with the fact that we can take $\top$ to be implicitly included on the left and $\bot$ on the right of each sequent, as $A \land \top$ and $A \lor \bot$ are both equivalent to $A$. That this is the case can be 

\medskip

\begin{prooftree}
    \AxiomC{}
    \RightLabel{\tiny{Axiom}}
    \UnaryInfC{$A \Rightarrow A$}
    \AxiomC{}
     \RightLabel{\tiny{EFQ}}
    \UnaryInfC{$\bot \Rightarrow B$}
    \RightLabel{\tiny{$L \to$}}
    \BinaryInfC{$A, \neg A \Rightarrow B$}
\end{prooftree}

\medskip

\medskip

\noindent EP:  I believe this is quite important for your ecumenical argument because, once we accept that negation is structural, disagreements between logics that allow different uses of conjunction, disjunction or negation might turn out to be disagreements about how structural features are handled. In fact, as shown by the two deductions I wrote before, whenever we internalise those three connectives in this way we already commit ourselves to validity of the excluded middle and of the law of non-contradiction. As such, by allowing multiple formulas on both sides of the sequent without imposing additional restrictions, we naturally end up in classical logic. This is quite evident when we consider some unilateral sequent calculi in which one-sided sequents internalising the excluded middle are always the starting point \cite{Schutte1977-SCHPT}\cite{Tait}\cite{Girard1995-GIRLLI}. This means, of course, that if we want to formalise paraconsistent logics, such as dual intuitionistic logic, we can restrict the antecedent of the sequents  \cite{Urbas1996-IGODL}, and if we want to formalise paracomplete logics \cite{Brendel2024-BREHCP-3}, such as intuitionistic logic, we can restrict the succedent. The dualities of the calculus and their structural internalisation are precisely what allows us to invalidate logical principles through structural restrictions.

\smallskip

\noindent LCP: I see! So the issue is that some dualities of classical logic disguise themselves as structural reasoning in such calculi. It makes perfect sense that intuitionistic logicians would find such structural manipulations unacceptable. However, there is one thing I do not understand. You seem to be talking about how structural internalisations of negation might be relevant for differentiating classical from intuitionistic logic. Although I have been scolded by our good friend Waleria von Pavla for saying so, it seems to me that classical and intuitionistic logic have a shared negation! Popper's proof that some natural definitions of classical and intuitionistic negation cannot coexist without collapsing \cite{Binder2017-BINPNO}\cite{Binder2022} certainly points in this direction. This is also the case with Joyal's collapse \cite{Strassburgerfirst10.1007/978-3-642-13962-8_45}\cite{Straburger2005OnTA}\cite{Lambek1986-LAMITH-2}\cite{Girard1991ANC} and its effect of identifying classical proofs, which can be transposed to intuitionistic negation because Glivenko's theorems tell us that both logics coincide in the negative fragment \cite{sep-intuitionistic-logic-development}\cite{GlivenkoEcumenical}. The collapse even has a simple, purely structural characterisation in sequent calculus \cite{girard1989proofs}!  This shows, I believe, that there is only one way of proving negative formulas, and also that classical and intuitionistic negations must have the same proof. In light of this, how do you think negation can be important for distinguishing the logics?

\smallskip

\noindent EP: That is an excellent point. It is undeniable that both logics are strongly connected through negation. However, I do not believe this poses any challenge to my account. I am not arguing in favour of separating the two negations. My argument is that, if a connective is internalised by the structure, it might be the case that two distinct logics have to interpret structures in a different way. Intuitionistic and classical logic have the same structural definition for negation, but since disjunction on the right is also structural this leads to purely structural proofs of the excluded middle. I think the role structural negation plays in this can be clarified by some examples. Gentzen famously pointed that, if we pick his classical sequent calculus but require the succedent to have at most one formula, the calculus becomes intuitionistic \cite{Gentzen1964-GENIIL-2}, so this restriction already blocks the proof. This is widely considered to be a purely structural change. At first glance it might seem that the internalisation of disjunction by commas on the right is responsible for this difference, but a sequent calculus due to Maehara \cite{Maehara1957-MAEEDD}\cite{Dragalin1988-DRAMII-3}, in which multiple succedents are generally allowed but rules for introducing implication (or negation) on the right require succedents with at most one formula, shows that the problem resides in interactions between those connectives and internalised disjunctions. It is quite reasonable to visualise this as a purely structural limitation which is less restrictive than that of Gentzen. If we go back to the structural proof of the excluded middle, Maehara's calculus blocks them not by disallowing multiple succedents, but by preventing formulas from being passed to the right whenever this results in a succedent with multiple formulas! This becomes even more obvious if we consider Kleene's system $G1$ instead, in which only the rules of weakening on the right and introduction of negation on the right are restricted \cite{KleeneManuscript-KLEITM}. Provided applications of Axiom only contain one formula on the right, it can be shown that every sequent appearing in a proof has at most one formula on the right. This is so precisely because, if we do not allow formulas to be passed from one side to the other trough negation introduction, this has the effect of changing the structure of all proofs! Since we regarded Maehara's and Kleene's limitations as purely structural and they does not affect disjunctions directly, we must conclude that they are restrictions on the structural internalisation of negation. So the idea of a connective being shared by two logics is entirely compatible with the idea of two calculi having to provide different structural internalisations of it, as it can be the case that interactions between two or more internalisations lead to purely structural proofs of principles one might wish to avoid.

%\smallskip

%\noindent LCP: I see your point, but I'm not entirely convinced. I understand that Maehara's calculus becomes intuitionistic due to the restriction on implications, but sequents may still contain negations on the right side. Instances of Axiom can contain multiple formulas on the right side \cite{Dragalin1988-DRAMII-3}, meaning that a negated formula could appear on the right side without having been introduced. it could be the case that, while implications are sometimes problematic

%In fact, I think it strengthens it!

\smallskip

\noindent LCP: Astonishing!! I have never thought about it that way! I already started suspecting that structural features might be ecumenically important after reading some works on systems with stoup \cite{Pereira2024}\cite{Marin10.1093/logcom/exae058}, but I'm not quite sure I would put it in those terms.  Absolutely amazing, I knew your insights would be outstanding but somehow you always manage to exceed my expectations!!

\smallskip 

\noindent EP, giggling: I always find your enthusiasm intoxicating!  We should all aspire to match it, although perhaps the only one that could dream of even coming close is that pupil of yours. Sadly, I think life in our gloomy London might have set him back a couple of years!

\smallskip

\noindent LCP: You mentioned that this is important for adapting my ecumenical arguments to the sequent setting. How so? I don't think stoups will do, as by separating classical and intuitionistic areas we are isolating different kinds of structural reasoning instead of reinterpreting them. Do you see any alternative?

\smallskip

\noindent EP: I do. I entirely agree that your new approach is not quite compatible with stoups, but there is an alternative. The key lies in reinterpreting controversial structural reasoning steps by relying on undisputed, structural common ground. In the case of classical and intuitionistic logic, we have a prime candidate: the \textit{antecedents}. I would support this claim of neutrality by arguing as follows. That multiple succedents can be reinterpreted in the antecedent is shown by the following result \cite{ONO2009246}:

%First, recall that, in my characterisation, only $L \neg$, $R \neg$ and $L \land$ are purely structural rules capable of operating on the antecedent.

\begin{proposition}\label{firstproposition}
  If $\Gamma \Rightarrow \Delta$ is derivable in classical sequent calculi, then $\Gamma, \neg \Delta \Rightarrow$ is derivable in intuitionistic sequent calculi, where $\neg \Delta = \{\neg A | A \in \Delta \}$.
\end{proposition}

\noindent EP: Which means that all classical derivations with multiple succedents can be transformed into intuitionistic derivations with none.  Quite serendipitously, since only conjunction and negation are internalised in antecedents, this transformation has the property of interpreting classical structures precisely in terms of connectives regarded by Prawitz as shared between both logics \cite{DBLP:journals/Prawitz15}. We can also strenghten this proposition by showing that the other direction holds:

\begin{proposition}
    If $\Gamma, \neg \Delta \Rightarrow$ is derivable in intuitionistic sequent calculi, then $\Gamma \Rightarrow \Delta$ is derivable in classical sequent calculi.
\end{proposition}

\noindent EP: Since it is simple and quite informative, let me quickly write down the \textbf{Proof}. Any intuitionistic derivation $\Pi$ of $\Gamma, \neg \Delta \Rightarrow$ is also a classical derivation of the same sequent. Since we are using the classical calculus, we can transform this derivations as follows:

\medskip

\begin{prooftree}
    \AxiomC{$\Pi$}
    \noLine
    \UnaryInfC{$\Gamma, \neg \Delta \Rightarrow$}
    \RightLabel{\tiny{$R \neg$}}
    \UnaryInfC{$\Gamma, \neg (\Delta  - \{A\}) \Rightarrow \neg \neg A$}
    \AxiomC{}
     \RightLabel{\tiny{Axiom}}
    \UnaryInfC{$A \Rightarrow A$}
    \RightLabel{\tiny{$R \neg$}}
    \UnaryInfC{$\Rightarrow \neg A, A$}
     \RightLabel{\tiny{$L \neg$}}
    \UnaryInfC{$\neg \neg A \Rightarrow A$}
     \RightLabel{\tiny{Cut}}
    \BinaryInfC{$\Gamma, \neg (\Delta  - \{A\}) \Rightarrow A$}
\end{prooftree}

\medskip

\noindent EP: If we keep on applying this procedure until all $A \in \Delta$ have been treated, we eventually obtain a classical derivation of $\Gamma \Rightarrow \Delta$, so Q.E.D. $\Box$. This assures mutual inteligibillity of the structural transformation, in the sense that the classical logician might agree that nothing is lost through this reinterpretation.

\smallskip

\noindent LCP: Mutual intelligibility does seem to be the main criterion for judging whether a system is properly ecumenical or not, so I'm convinced that this works! But don't forget that we still have to reintepret the inferences!!

\smallskip

\noindent EP: Of course, I was about to get to that! Since we no longer have an explicit \textit{reductio ad absurdum} rule to reinterpret, we have to reinterpret structures appearing in inferences. Once again, uniform interpretations reinterpret proofs, whereas non-uniform ones reinterpret connectives. This time, let us start with the connectives-based approach. To me it seems that the best way to do this is to consider the introduction rules of each connective and reinterpret their premises. For instance, consider the classical rules for disjunction:

\medskip

\begin{prooftree}
\AxiomC{}
\noLine
\UnaryInfC{$\Gamma, A \Rightarrow  \Delta$}
\AxiomC{}
\noLine
\UnaryInfC{$\Gamma', B \Rightarrow  \Delta'$}
    \RightLabel{\tiny{$L \lor$}}
\BinaryInfC{$\Gamma, \Gamma', A \lor B \Rightarrow \Delta, \Delta'$}
\quad
\DisplayProof
\quad
\AxiomC{}
\noLine
    \UnaryInfC{$\Gamma \Rightarrow A, B, \Delta$}
    \RightLabel{\tiny{$R \lor$}}
    \UnaryInfC{$\Gamma \Rightarrow A \lor B, \Delta$}
\end{prooftree}

\medskip

\noindent EP: Given any classical derivation of the premises, the transformation yields an acceptable intuitionistic derivation reinterpreting the structure. The transformed structures can then be used to make sense of the classical inferences by defining ecumenical connectives on the left and on the right. If we rephrase the rules by replacing the premises with their transformations, we get the following:

\medskip

\begin{prooftree}
\AxiomC{}
\noLine
\UnaryInfC{$\Gamma, A,  \neg \Delta \Rightarrow$}
\AxiomC{}
\noLine
\UnaryInfC{$\Gamma', B, \neg \Delta' \Rightarrow$}
    \RightLabel{\tiny{$L \lor_c$}}
\BinaryInfC{$\Gamma, \Gamma', \neg \Delta, \neg \Delta',  A \lor_{c} B \Rightarrow$}
\quad
\DisplayProof
\quad
\AxiomC{}
\noLine
    \UnaryInfC{$\Gamma, \neg \Delta,  \neg A, \neg B \Rightarrow$}
    \RightLabel{\tiny{$R \lor_c$}}
    \UnaryInfC{$\Gamma, \neg \Delta \Rightarrow A \lor_c B$}
\end{prooftree}

\medskip

\noindent EP: Since $\Gamma$ and $\Gamma'$ are arbitrary, there is no need to represent $\neg \Delta$ and $\neg \Delta'$ explicitly in the new rules. This means that we can simplify them as follows:

\medskip

\begin{prooftree}
\AxiomC{}
\noLine
\UnaryInfC{$\Gamma, A \Rightarrow$}
\AxiomC{}
\noLine
\UnaryInfC{$\Gamma', B \Rightarrow$}
    \RightLabel{\tiny{$L \lor_c$}}
\BinaryInfC{$\Gamma, \Gamma',  A \lor_{c} B \Rightarrow$}
\quad
\DisplayProof
\quad
\AxiomC{}
\noLine
    \UnaryInfC{$\Gamma,  \neg A, \neg B \Rightarrow$}
    \RightLabel{\tiny{$R \lor_c$}}
    \UnaryInfC{$\Gamma, \Rightarrow A \lor_c B$}
\end{prooftree}

\medskip

\noindent EP: Which are easily shown to be equivalent to Prawitz's natural deduction rules for classical connectives, even though they were reached through inference transformations. However, something different happens with implication:

\medskip

\begin{prooftree}
    \AxiomC{}
    \noLine
    \UnaryInfC{$\Gamma \Rightarrow A, \Delta$}
     \AxiomC{}
     \noLine
    \UnaryInfC{$ \Gamma', B \Rightarrow \Delta'$}
    \RightLabel{\tiny{$L \to$}}
    \BinaryInfC{$\Gamma, \Gamma', A \to B \Rightarrow \Delta, \Delta'$}
    \quad
    \DisplayProof
    \quad
     \AxiomC{}
    \noLine
    \UnaryInfC{$\Gamma, A \Rightarrow B, \Delta$}
    \RightLabel{\tiny{$R \to$}}
     \UnaryInfC{$\Gamma \Rightarrow A \to B, \Delta$}
\end{prooftree}

\medskip

\noindent EP: Which, after reinterpretation and simplification, becomes the following:

\begin{prooftree}
    \AxiomC{}
    \noLine
    \UnaryInfC{$\Gamma, \neg A\Rightarrow$}
     \AxiomC{}
     \noLine
    \UnaryInfC{$ \Gamma', B \Rightarrow$}
    \RightLabel{\tiny{$L \to_c$}}
    \BinaryInfC{$\Gamma, \Gamma', A \to_c B \Rightarrow$}
    \quad
    \DisplayProof
    \quad
     \AxiomC{}
    \noLine
    \UnaryInfC{$\Gamma, A, \neg B \Rightarrow$}
    \RightLabel{\tiny{$R \to_c$}}
     \UnaryInfC{$\Gamma \Rightarrow A \to_c B$}
\end{prooftree}

\medskip

\noindent EP: Interestingly, the left introduction rule does not correspond to Prawitz's natural deduction rule, even though the right introduction does! It correspond to the following rule instead:

\begin{prooftree}
    \AxiomC{$A \to_c B$}
    \AxiomC{$[\neg A]$}
    \noLine
    \UnaryInfC{.}
     \noLine
    \UnaryInfC{.}
     \noLine
    \UnaryInfC{.}
     \noLine
    \UnaryInfC{$\bot$}
      \AxiomC{$[B]$}
    \noLine
    \UnaryInfC{.}
     \noLine
    \UnaryInfC{.}
     \noLine
    \UnaryInfC{.}
     \noLine
    \UnaryInfC{$\bot$}
    \RightLabel{\tiny{$E \to^{*}_c$}}
    \TrinaryInfC{$\bot$}
\end{prooftree}

\medskip

\noindent EP: Although this is not immediate, the effect of this rule can be simulated through Prawitz's rule, and vice-versa. The transformations are quite elegant:

\begin{prooftree}
    \AxiomC{$A \to_c B$}
    \AxiomC{$[\neg A]$}
    \noLine
    \UnaryInfC{$\Pi$}
   \noLine
    \UnaryInfC{$\bot$}
      \AxiomC{$[B]$}
     \noLine
    \UnaryInfC{$\Pi'$}
   \noLine
    \UnaryInfC{$\bot$}
    \RightLabel{\tiny{$E \to^{*}_c$}}
    \TrinaryInfC{$\bot$}
    \DisplayProof
    \quad
    $\Rightarrow$
    \quad
    \AxiomC{$A \to_c B$}
    \AxiomC{$[A]^{2}$}
    \AxiomC{$[B]^{1}$}
     \noLine
    \UnaryInfC{$\Pi'$}
   \noLine
    \UnaryInfC{$\bot$}
    \RightLabel{\tiny{$I \to, 1$}}
    \UnaryInfC{$\neg B$}
     \RightLabel{\tiny{$E \to_c$}}
    \TrinaryInfC{$\bot$}
    \RightLabel{\tiny{$I \to, 2$}}
    \UnaryInfC{$\neg A$}
    \noLine
    \UnaryInfC{$\Pi$}
    \noLine
    \UnaryInfC{$\bot$}
\end{prooftree}

\begin{bprooftree}
    \AxiomC{$A \to_c B$}
    \AxiomC{$\Pi$}
    \noLine
    \UnaryInfC{$A$}
     \AxiomC{$\Pi'$}
    \noLine
    \UnaryInfC{$\neg B$}
        \RightLabel{\tiny{$E \to_c$}}
    \TrinaryInfC{$\bot$}
    \DisplayProof
    \quad
    $\Rightarrow$
    \quad
    \AxiomC{$A \to_c B$}
    \AxiomC{$[\neg A]^1$}
     \AxiomC{$\Pi$}
    \noLine
   \UnaryInfC{$A$}
     \RightLabel{\tiny{$E \to$}}
    \BinaryInfC{$\bot$}
    \AxiomC{$[B]^{2}$}
      \AxiomC{$\Pi'$}
    \noLine
    \UnaryInfC{$\neg B$}
     \RightLabel{\tiny{$E \to$}}
    \BinaryInfC{$\bot$}
    \RightLabel{\tiny{$E \to^{*}_c, 1, 2$}}
    \TrinaryInfC{$\bot$}
\end{bprooftree}

\bigskip

\noindent EP: The following reduction can also be used to prove normalisation: 

\bigskip

\begin{prooftree}
\AxiomC{$[A]$}
\AxiomC{$[\neg B]$}
\noLine
\BinaryInfC{$\Pi$}
\noLine
\UnaryInfC{$\bot$}
\RightLabel{\tiny{$I \to_c$}}
\UnaryInfC{$A \to_c B$}
\AxiomC{$[\neg A]$}
\noLine
\UnaryInfC{$\Pi'$}
\noLine
\UnaryInfC{$\bot$}
\AxiomC{$[B]$}
\noLine
\UnaryInfC{$\Pi''$}
\noLine
\UnaryInfC{$\bot$}
\RightLabel{\tiny{$E \to^{*}_{c}$}}
\TrinaryInfC{$\bot$}
\quad
\DisplayProof
\quad
$\Rightarrow$
\AxiomC{$[A]$}
\AxiomC{$[B]$}
\noLine
\UnaryInfC{$\Pi''$}
\noLine
\UnaryInfC{$\bot$}
\RightLabel{\tiny{$I \to$}}
\UnaryInfC{$\neg B$}
\noLine
\BinaryInfC{$\Pi$}
\noLine
\UnaryInfC{$\bot$}
\RightLabel{\tiny{$I \to$}}
\UnaryInfC{$\neg A$}
\noLine
\UnaryInfC{$\Pi'$}
\noLine
\UnaryInfC{$\bot$}
\end{prooftree}

\bigskip

\noindent EP: They are unusual due to the use of $I \to_{i}$, but they do not bring about any technical difficulties. Provided we use a metric regarding $\neg A$ and $\neg B$ as less complex than $A\to_c B$, all new maximal formulas are of lesser complexity, so the proof of normalisation follows through.

\smallskip

\noindent LCP: That's very neat! I didn't doubt for a second that, deep down, natural deduction was always in your heart!

\smallskip

\noindent EP: You wish! As always, sequent calculus is much more adequate for this proof. It provides an interesting explanation of why negation introduction has to be used in reductions. If you consider the broad concept of structural rules I presented before, the proof becomes purely structural, even though it uses logical rules. Cut permutations can be done as follows:

\medskip

\begin{prooftree}
    \AxiomC{}
    \noLine
    \UnaryInfC{$\Gamma, A, \neg B \Rightarrow$}
    \RightLabel{\tiny{$R \to_c$}}
     \UnaryInfC{$\Gamma \Rightarrow A \to_c B$}
    \AxiomC{}
    \noLine
    \UnaryInfC{$\Gamma', \neg A\Rightarrow$}
     \AxiomC{}
     \noLine
    \UnaryInfC{$ \Gamma'', B \Rightarrow$}
    \RightLabel{\tiny{$L \to_c$}}
    \BinaryInfC{$\Gamma, \Gamma', A \to_c B \Rightarrow$}
    \RightLabel{\tiny{Cut}}
     \BinaryInfC{$\Gamma, \Gamma', \Gamma'' \Rightarrow $}
\end{prooftree}

\medskip

\noindent EP: Is most elegantly converted to:

\medskip

\begin{prooftree}
\AxiomC{}
\noLine
\UnaryInfC{$\Gamma'', B \Rightarrow$}
\UnaryInfC{$\Gamma'' \Rightarrow \neg B$}
        \AxiomC{}
        \noLine
    \UnaryInfC{$\Gamma, A, \neg B \Rightarrow$}
    \RightLabel{\tiny{$R \neg$}}
    \UnaryInfC{$\Gamma, \neg B \Rightarrow\neg A$}
       \AxiomC{}
    \noLine
    \UnaryInfC{$\Gamma', \neg A\Rightarrow$}
    \RightLabel{\tiny{Cut}}
    \BinaryInfC{$\Gamma, \Gamma', \neg B \Rightarrow$}
    \RightLabel{\tiny{Cut}}
    \BinaryInfC{$\Gamma, \Gamma', \Gamma'' \Rightarrow$}
\end{prooftree}

\medskip

\noindent EP: Provided we once again define a measure of complexity that treats both $\neg  A$ and $\neg B$ as less complex than $A \to_c B$, this could be used to prove cut elimination. Since our new rules were obtained through a structural transformation relying on the internalisation of negation, it is quite fitting that cut elimination requires us revert the transformation by using the $R \neg$ rule. Unlike in natural deduction, this procedure makes the structural relation between transformations and their reversals quite evident! This shows that the ecumenical rules obtained through structural reinterpretations do not necessarily correspond to Prawitz's, meaning that this perspective brings something new to the table! Incidentally, it proves once and for all that sequent calculus is superior to natural deduction!

\smallskip

\noindent LCP, pretending not to have heard the last part: Absolutely amazing! Quite complicated, yet quite elegant! But what about proof translations?

\smallskip

\noindent EP: I would be tempted to characterise it as a structure translation instead of a proof translation, but since the structure clearly internalises classical modes of reasoning perhaps there is no real difference. In any case, just like in natural deduction, we have to rely on uniform interpretations. So, given an arbitrary $A$, the classical sequents $\Gamma, A \Rightarrow \Delta $ and $\Gamma \Rightarrow A, \Delta$, after being reinterpreted through Proposition \ref{firstproposition} and simplified, would become the following:

\medskip

\begin{prooftree}
\AxiomC{}
\noLine
\UnaryInfC{$\Gamma, A \Rightarrow$}
\RightLabel{\tiny{$L^c$}}
\UnaryInfC{$\Gamma, A^{c} \Rightarrow$}
\qquad
\DisplayProof
\qquad
    \AxiomC{}
    \noLine
    \UnaryInfC{$\Gamma, \neg A \Rightarrow$}
    \RightLabel{\tiny{$R^c$}}
    \UnaryInfC{$\Gamma \Rightarrow A^c$}
\end{prooftree}

\medskip

\noindent EP: Just like in the case of implication, the right rule is similar to the rule $I^{c}$ you mentioned, which is found in the system called $ECI$ \cite{EcumenismoMestrado}. On the other hand, the left rule is different from the elimination rule $E^{c}$ originally paired with $I^{c}$:

\medskip

\begin{prooftree}
    \AxiomC{}
   \noLine
    \UnaryInfC{}
     \noLine
    \UnaryInfC{}
     \noLine
    \UnaryInfC{}
    \noLine
    \UnaryInfC{}
    \noLine
    \UnaryInfC{}
    \noLine
    \UnaryInfC{}
    \noLine
    \UnaryInfC{$A^{c}$}
    \AxiomC{}
      \noLine
    \UnaryInfC{}
     \noLine
    \UnaryInfC{}
     \noLine
    \UnaryInfC{}
    \noLine
    \UnaryInfC{}
    \noLine
    \UnaryInfC{}
    \noLine
    \UnaryInfC{$\neg A$}
    \RightLabel{\tiny{$E^{c}$}}
    \BinaryInfC{$\bot$}
    \qquad
    \DisplayProof
    \qquad
     \AxiomC{$A^{c}$}
    \AxiomC{$[A]$}
    \noLine
    \UnaryInfC{.}
    \noLine
    \UnaryInfC{.}
    \noLine
    \UnaryInfC{.}
    \noLine
    \UnaryInfC{$\bot$}
    \RightLabel{\tiny{$E_{*}^{c}$}}
    \BinaryInfC{$\bot$}
\end{prooftree}

\medskip

\noindent EP: The new proofs are analogous to the previous ones, so I'm not writing them down. I would leave them to the reader if we had one! In any case, since the idea is reliant on structural features usually present only in sequent calculus, I would be surprised if it came up organically in other approaches, as they treat natural deduction and sequent calculus equally. This goes to show that your inferential idea produces different results depending on the setting!

\section{Finale: Much Ado About $\varnothing$}

\noindent LCP: One thing that is becoming clear to me is that the absurdity constant of natural deduction, which takes the shape of the empty set of formulas in the sequent setting, plays a very important structural role in classical and intuitionistic logic. It seems to me that the constant is a structural marker which coordinates the positive and negative side of the calculus! So after introducing a negation we move to the negative, or refutational, side of the calculus, and after applying \textit{reductio ad absurdum} we go back. This can be done freely in classical logic, but in intuitionistic logic one burns the bridge after switching to negations. In sequent calculus this idea is implicitly used through the internalisations of De Morgan dualities, which allows harmonic rules to be defined through the harmonic relations between the positive and negative side. The idea that the bottom is a structural marker \cite{Murzi2018}\cite{Tennant1999} used for coordinating proofs and refutations \cite{Rumfittde10317d-1522-3cd7-8fe0-4eaaeca75bd9} is not new, but I believe some of its aspects are underexplored. In particular, differences in coordination between positive proofs and negations might account for the differences between classical and intuitionistic logic.

\smallskip

\noindent EP: I entirely agree. This view that the positive and negative sides of a logic can be independent yet harmonious have been explored in many studies on what is called logical bilateralism \cite{wansing10.1093/logcom/ext035}\cite{Rumfittde10317d-1522-3cd7-8fe0-4eaaeca75bd9}\cite{blasio17}. This harmonious nature can be characterised, both syntactically and semantically, in terms of isomorphisms between proofs and refutations \cite{FrancezProof10.1093/logcom/exu035}\cite{barrosonascimento2025bilateralbaseextensionsemantics}. Interestingly, it is possible to pass from the positive to the negative side of the calculus through coordination principles which, structurally speaking, behave just like \textit{ex falso sequitur quodlibet} and \textit{reductio ad absurdum}. Whenever free passage from one side to the other is always allowed, we end up justifying classical logic \cite{Rumfittde10317d-1522-3cd7-8fe0-4eaaeca75bd9}. Surprisingly, the situation is a little bit different with intuitionistic logic. As is often the case, when working in a constructive setting we become able to make fine-grained distinctions which cannot be made classically. The positive and negative sides of intuitionistic logic are asymmetrical, but only if we use the standard definition of negation and make it equivalent to $A \to \bot$. If, on the other hand, we define negation symmetrically, we end up in Nelson's logic of strong negation \cite{Nelson1950-NELCF-2}. The main difference is that, while the traditional intuitionistic negation $A \to \bot$ holds whenever the assumption that there is a proof of $A$ leads to a contradiction (meaning that no such proof can exist), Nelson's strong negation $\sim A$ requires us to actually produce a counterexample to $A$. Just like the positive fragment requires proofs, the negative fragment requires (isomorphic) refutations. Traditional intuitionistic negation is asymmetrical because negations have less substantive content than proofs! This can actually be proved; if we allow strong negation and weak negation to coexist and use a bilateral version of \textit{ex falso sequitur quodlibet} to coordinate the positive and negative sides of the logic, we can show that the existence of a counterexample is sufficient to guarantee that there is no proof, but absence of proof is not sufficient for producing a counterexample \cite{barrosonascimento2025bilateralistbaseextensionsemanticsincompatible}. This does require this principle, however. Without coordination, nothing prevents proofs and refutations of the same object from coexisting \cite{barrosonascimento2025bilateralistbaseextensionsemanticsincompatible}, so a refutation of an object cannot guarantee absence of any proofs of it. Naturally, this uncoordinated logic is paraconsistent \cite{wansing10.1093/logcom/ext035}. Regardless of the use of coordinating principles, the act of treating proofs and refutations on equal footing restores both the De Morgan dualities and the possibility of going from ``one side to the other", as now we have both $A \to (\sim \sim A)$ and $(\sim \sim A) \to A$. In order to go from this logic to a classical bilateral one we would need to add an intuitionistically unacceptable coordination principle that collapses them, thus extending the symmetries of Nelson's strong negation to the traditional definition of negation as $A \to \bot$.

\smallskip

\noindent LCP: Although it has been a long time since I read Nelson's paper, I do remember he argues that we should forgo intuitionistic negation and use only strong negation, which is not what you're arguing for. It's quite interesting that we can have a ``negative ecumenical system" which, by allowing both negations to coexist, allows us to study relations between them! So, if I understand correctly, we do have a strong, symmetrical, constructive negation and a weak, asymmetrical, slighly less constructive negation, and classical logic can be obtained bilaterally by collapsing both notions in order to make them both symmetric.

\smallskip

\noindent EP: Precisely. I am quite new to bilateralism, but I'm already very fond of it!

\smallskip

\noindent LCP: I think this is also a good example of how powerful logical ecumenism can be! Just like ecumenical systems for intuitionistic and classical connectives helps us make sense of the differences between them, this bilateral ecumenism clarifies relations existing between two distinct constructive notions of negation!

\smallskip

\noindent EP: Precisely! Ecumenism can offer both technical and conceptual contributions to the study of interactions between logics!

\smallskip

\noindent LCP: Well, Ella, this was a lovely chat. I could talk to you all day, but I have to fly to Rio de Janeiro. My friends there say they want to give me a special book as a gift, but they are being quite mysterious about it and just won't tell which one!  I'll pick up my \textit{croissant} and leave you to your tea. \textit{Au revoir}!

\smallskip

\noindent EP: Oh, I know which book it is and I'm positive you'll love it. Goodbye, dear Louis Charles! Hope to see you again soon!

\bibliographystyle{plain}
\bibliography{references}

\end{document}